\documentclass{nature}

\usepackage{acronym}
\usepackage{amsmath}
\usepackage{amssymb}
\usepackage{booktabs}
\usepackage{mathtools}
\usepackage{xcolor}
\usepackage{textcomp}
\usepackage{units}
\usepackage{soul}
\usepackage{subfig}     
\usepackage{array}
\usepackage{comment}
\usepackage{multirow}
\usepackage{enumitem}
\usepackage{graphicx}
\usepackage{listings}
\usepackage{url}
\usepackage{times}
\usepackage{newtxtext}
\usepackage{newtxmath}

\newcolumntype{H}{>{\setbox0=\hbox\bgroup}c<{\egroup}@{}}

\definecolor{codegreen}{rgb}{0,0.6,0}
\definecolor{codegray}{rgb}{0.5,0.5,0.5}
\definecolor{codepurple}{rgb}{0.58,0,0.82}
\lstdefinestyle{mystyle}{
  commentstyle=\color{codegreen},
  keywordstyle=\color{magenta},
  numberstyle=\tiny\color{codegray},
  stringstyle=\color{codepurple},
  basicstyle=\footnotesize,
  breakatwhitespace=false,
  breaklines=true,
  captionpos=b,
  keepspaces=true,
  numbers=left,
  numbersep=5pt,
  showspaces=false,
  showstringspaces=false,
  showtabs=false,
  tabsize=2
}
\usepackage{hyperref}
\hypersetup{
    colorlinks=true,
    linkcolor=blue,
    filecolor=magenta,
    urlcolor=cyan,
    citecolor=blue,
}

\let\BHincludegraphics\includegraphics
\AtBeginDocument{\let\includegraphics\BHincludegraphics}
\makeatletter
\renewenvironment{figure}{\@float{figure}}{\end@float}
\renewenvironment{table}{\@float{table}}{\end@float}
\makeatother
\let\botrule\bottomrule
\newenvironment{tablenotes}{\par\smallskip\footnotesize
  \begin{list}{}{\setlength{\leftmargin}{0pt}\setlength{\topsep}{0pt}}}
  {\end{list}}

\newif\ifpreview
\previewtrue
\newcommand{\bodyslot}{\ifpreview\leavevmode\par\fi}
\newcommand{\previewbreak}{\ifpreview\clearpage\fi}
\newcommand{\chanceeq}{\ref{eq3}}

\begin{document}
\title{The Gaia-BHOI-074 triple system with a wide outer orbit}
\author{Yunlang Guo$^{1}$\thanks{E-mail: yunlang@ynao.ac.cn},
Bo Wang$^{1}$\thanks{E-mail: wangbo@ynao.ac.cn},
Jiao Li$^{1}$ and
Luhan Li$^{1}$}

\maketitle
\begin{affiliations}
\item International Centre of Supernovae (ICESUN),
Yunnan Key Laboratory of Supernova Research,
Yunnan Observatories, Chinese Academy of Sciences,
Kunming 650216, China
\end{affiliations}

\begin{abstract}
\renewcommand{\baselinestretch}{1.65}\selectfont
The natal kicks imparted to black holes (BHs) remain poorly constrained,
and the survival of wide hierarchical triples offers a sensitive probe of BH formation.
Here we identify a comoving star located $4.827^{\prime\prime}$ southeast of Gaia-BHOI-074,
a candidate dormant BH binary.
The two sources have consistent parallaxes
and a relative proper motion of only $0.0266\,\mathrm{mas\,yr^{-1}}$.
At a common distance of 2~kpc, these correspond to a
projected separation of 9655~au and a relative transverse
speed of $0.25\,\mathrm{km\,s^{-1}}$.
The probability of finding a chance astrometric match
within $4.827^{\prime\prime}$ is $2.73\times10^{-4}$.
Although both sources may belong to the young stellar
association Theia~1651,
such close comoving pairs are very rare even within the association.
These results suggest that the comoving star may be a wide
tertiary companion to Gaia-BHOI-074.
Gravitational binding requires a radial velocity difference
of less than $\sim3\,\mathrm{km\,s^{-1}}$, which remains
poorly constrained by the available spectra.
If the unseen companion of $\sim17\,M_{\odot}$ is indeed a BH and the tertiary remains gravitationally bound,
the survival of this young triple system could constrain
the mass loss and natal kick associated with BH formation.
\end{abstract}
\previewbreak

\renewcommand{\baselinestretch}{0.5}
\ifpreview\nocite{*}\fi

Most massive stars form in multiple systems and
the fraction of stars with two or more companions increases with primary mass\cite{Sana2014,Moe2017}.
The newly formed black hole (BH) may receive a natal kick when a massive star collapses,
but the magnitude of kick velocity remains poorly constrained.
In a wide hierarchical triple, even a small natal kick
imparted to a BH in the inner binary can unbind the
distant tertiary\cite{Pijloo2012}.
Therefore,
the survival of such systems provides a sensitive probe of BH natal kicks\cite{Burdge2024}.

Burdge et al.\cite{Burdge2024} identified a comoving subgiant
at a projected separation of about 3500~au from the black hole binary V404 Cygni.
They constrained the natal kick using the condition that the tertiary remains bound after the BH forms.
Identifying such tertiary companions is more difficult in young associations.
Gandhi et al.\,\cite{Gandhi2026} identified a candidate tertiary companion
to the Be binary MWC~656 at a projected separation of about \(35000\) au.
However, several other stars in the vicinity of the system share similar proper motions,
so it remains unclear whether the candidate tertiary is gravitationally bound to the inner binary.

Gaia Data Release 4 (DR4)\cite{GaiaCollaboration2026a} lists
Gaia-BHOI-074 (hereafter 074) as a dormant black hole binary candidate\cite{GaiaCollaboration2026b}.
The visible component of 074, BD$-14^\circ$ 5027, is a B0.2 Ib supergiant\cite{Villasenor2021},
and its radial-velocity variations are consistent with an astrometric orbit of $\sim547$ d\cite{An2026}.
Here we report the discovery of a comoving star located $4.827^{\prime\prime}$ southeast of 074.
The two sources have very similar proper motions and consistent parallaxes,
suggesting that 074 may be part of a wide hierarchical triple.

\previewbreak
\section*{Results}\label{sec:results}
\subsection{Identification and relative motion of the candidate tertiary}\label{sec:identification}
\begin{figure}[!htbp]
  \centering
  \includegraphics[width=.94\linewidth]{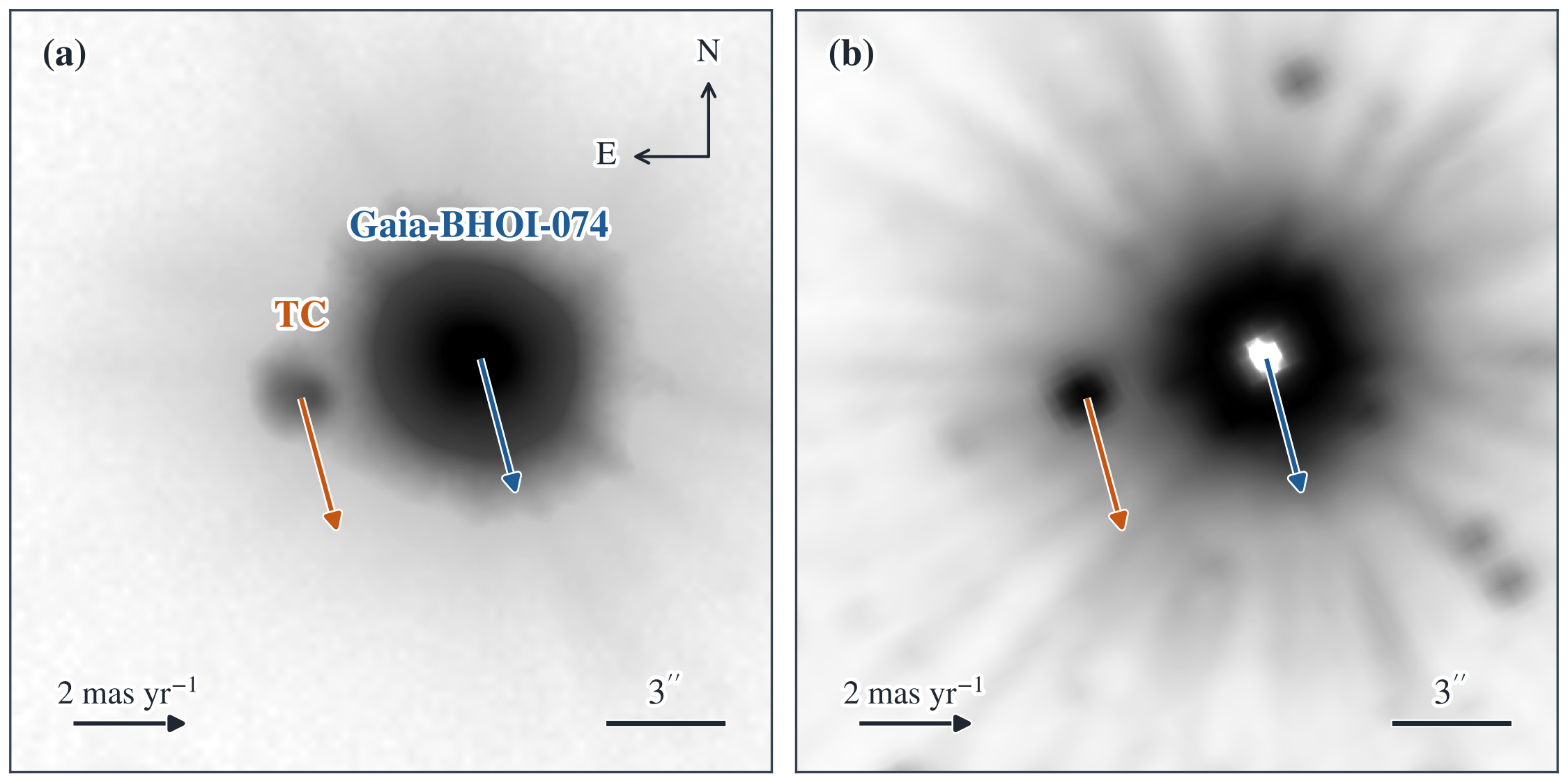}
  \caption{\textbf{Multi-band images of Gaia-BHOI-074 and its candidate tertiary.}
  Panel (a): VPHAS+ H$\alpha$ image.
  Panel (b): VVVX $J$-band image. The white core of 074 in panel (b) is saturated.
  Both images span $20^{\prime\prime}\times20^{\prime\prime}$, with north up and east to the left.
  The blue and orange arrows show the barycentric proper motion of 074 and the proper motion of TC, respectively.
  Their lengths correspond to the angular displacements expected over 1500 yr at constant proper motion.}
  \label{fig:imaging}
\end{figure}

\bodyslot
We identified a candidate tertiary companion (TC) located 4.827~arcsec south-east of 074 and
5.1~mag fainter in the \textit{Gaia} $G$ band.
Figure~\ref{fig:imaging} shows VPHAS+ H$\alpha$ and VVVX $J$-band images\cite{Drew2014,Saito2024},
and both images resolve TC at its Gaia catalogue position.
The \textit{Gaia}~DR4 non-single-star (NSS) orbital solution for 074 and six-parameter solution for TC
give a relative proper motion of just 0.0296~mas\,yr$^{-1}$ (Extended Data~Table~\ref{table:solutions}).
Using five years of \textit{Gaia} epoch astrometry comprising 83 transits of 074 and 71 of TC,
we independently determined the proper motions and parallaxes of 074 and TC.
To determine the barycentric proper motion of 074,
we accounted for the photocentric orbit of the unresolved inner binary\cite{Shahaf2019}.

\begin{figure}[!htbp]
  \centering
  \includegraphics[width=1\linewidth]{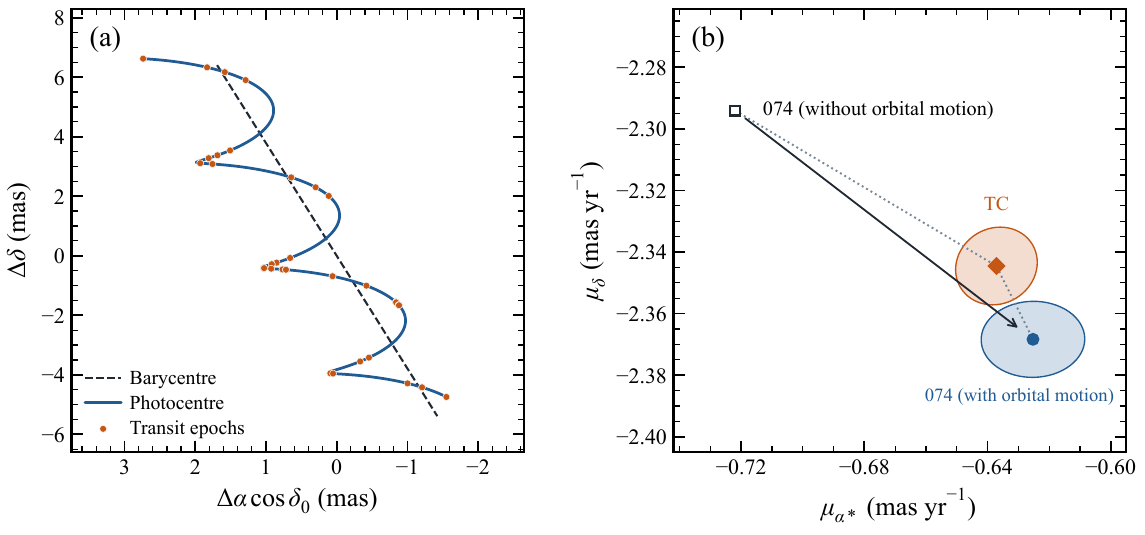}
  \caption{\textbf{Effect of the photocentric orbit on the inferred proper motion of the inner binary.}
  Panel (a): Motion of the centre of mass (dashed line) and photocentre (solid line) after removal of annual parallax.
  Orange points mark the predicted positions of the photocentre at the epochs of the Gaia transits. The two axes have different scales.
  Panel (b): The arrow shows the shift in the inferred proper motion of 074 from the five-parameter fit (open square) to the fit including the photocentric orbit (blue point). Grey dotted lines connect each solution to TC (orange diamond).
  The blue and orange ellipses enclose the joint 68\% confidence regions for the two proper-motion components of 074 and TC, respectively.}
  \label{fig:astrometry}
\end{figure}

Figure~\ref{fig:astrometry} shows the track of the photocentre of 074 and its effect on the inferred proper motion.
Fitting only position, proper motion and parallax to the
same epoch astrometry gave a relative proper motion of 0.0987~mas~yr$^{-1}$.
We then included the photocentric orbit of 074 in the fit to the same observations.
This substantially reduced the along-scan residuals
(Extended Data Figure~\ref{fig:al}) and lowered the relative
proper motion to 0.0266~mas\,yr$^{-1}$, in good agreement
with the catalogue value.
In addition,
the zero-point-corrected parallaxes from the independent fits are
0.4989~$\pm$~0.0162~mas for 074 and 0.5139~$\pm$~0.0155~mas for TC.
Their difference (TC minus 074) is +0.0150~$\pm$~0.0181~mas, consistent with zero.
At a common distance of 2~kpc, the angular separation and relative proper motion
correspond to a projected separation of about 9655~au and a relative transverse speed of only 0.25~km\,s$^{-1}$.
The nearly identical proper motions and consistent parallaxes of 074 and TC provide strong evidence for
a physical association between the two sources.

\begin{figure}[!htbp]
  \centering
  \includegraphics[width=1\linewidth]{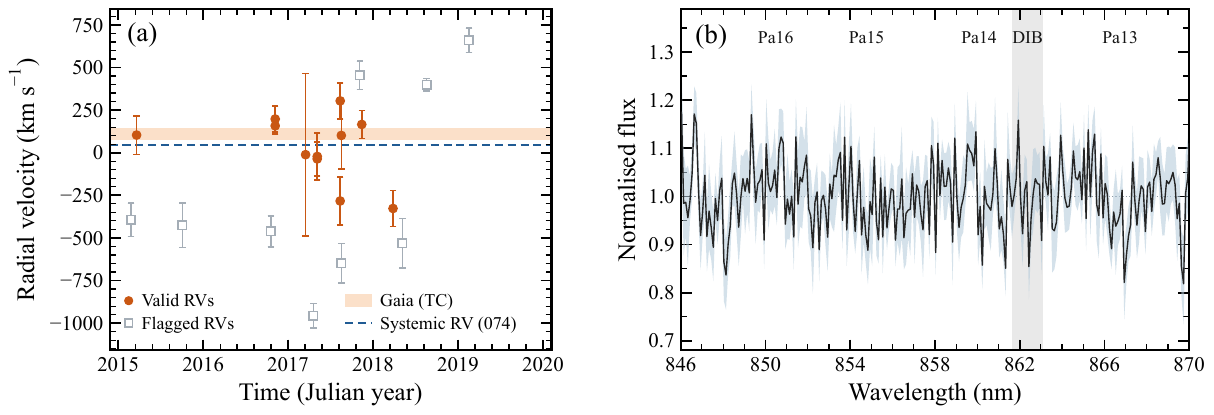}
  \caption{\textbf{\textit{Gaia} epoch radial velocities and co-added RVS spectrum of TC.}
  Panel (a): Radial velocities from 20 of the 26 Gaia transits.
Filled orange circles and open grey squares indicate the 11 valid and nine flagged measurements, respectively.
Error bars indicate $\pm1\sigma$.
  The orange band indicates the $1\sigma$ uncertainty in the catalogue radial velocity of TC.
The dashed blue line marks the systemic velocity of 074 measured by An et al.\cite{An2026}
  Panel (b): The black curve shows the inverse-variance-weighted mean of all 26 normalised spectra. The light blue band encloses the central 68\% of the flux distribution obtained by resampling observing days.
  Labels indicate the reference positions of the hydrogen Paschen lines. Grey shading marks the diffuse interstellar band (DIB) near 862\,nm.}
  \label{fig:rv}
\end{figure}

We next examined the radial velocities of the two sources to determine whether they move together along the line of sight.
An et al.\cite{An2026} fitted the inner orbit to 19 Gaia epoch radial velocities
and obtained a systemic radial velocity of $+47.4\pm2.4$~km~s$^{-1}$.
The Gaia DR4 catalogue gives $+110.4\pm37.4$~km~s$^{-1}$ for TC, higher than the systemic radial velocity of 074.
However, the single-epoch spectra of TC have a low signal-to-noise ratio (S/N).
Among the 26 transits recorded by the Gaia Radial Velocity Spectrometer (RVS), the median per-pixel S/N is only 1.41 and the maximum is 2.15.
Figure~\ref{fig:rv} shows the epoch radial velocities and the co-added spectrum of TC obtained with the
\textit{Gaia} RVS.
Even the 11 radial velocities that pass the \textit{Gaia} quality cuts span $-$327 to +304~km\,s$^{-1}$ (see Figure~\ref{fig:rv}a).
We then co-added all 26 spectra to look for absorption lines with a common Doppler shift (see Figure~\ref{fig:rv}b).
The co-added spectrum shows a weak absorption feature near 866 nm,
and the other lines show no consistent Doppler shift.
We also jointly fitted the epoch spectra using eight different stellar templates,
but none could provide a statistically significant detection across the full search.
Therefore,
the Gaia RVS data cannot provide a reliable radial velocity for TC.
Follow-up spectroscopy with a higher S/N is needed to determine
whether its radial velocity is consistent with the systemic velocity of 074.
\subsection{Chance alignments and comoving pairs in Theia 1651}\label{sec:theia}\bodyslot

We estimated the probability of a chance alignment with
a field star following the approach used for
V404~Cygni\cite{Burdge2024}.
We selected comparison stars within $0.5^\circ$ of 074,
excluding the central 4.827~arcsec to avoid including TC.
We found that among 2405 comparison stars,
only 38 satisfy both the parallax and proper-motion criteria.
For a locally uniform distribution of matching stars,
the probability of finding at least one such star within 4.827~arcsec of 074
is 2.73 $\times 10^{-4}$ (Extended Data~Figure~\ref{fig:chance}).

\begin{figure}[!htbp]
  \centering
  \includegraphics[width=1\linewidth]{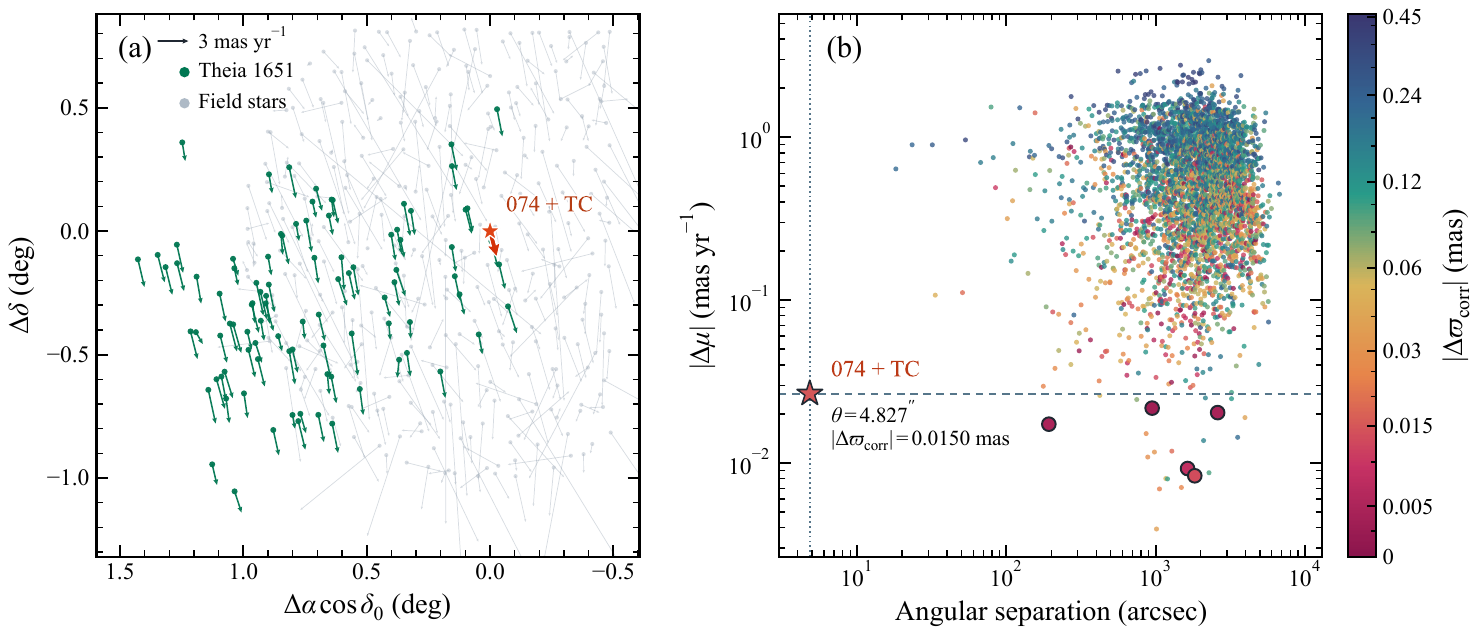}
  \caption{\textbf{Spatial distribution and relative proper motions of Theia 1651 members.}
  Panel (a): Green points mark the 93 members other than TC. Grey points show 340 stars absent from the membership list, sampled by sector within $1^{\circ}$ of 074.
  Arrows show proper motions. The positions of 074 and TC overlap at this scale. The red-orange arrow shows the centre-of-mass proper motion of 074.
  Panel (b): Relative proper motion versus angular separation for the 4095 pairs formed from the 91 comparison stars with corrected parallaxes.
  Colour encodes the absolute difference in corrected parallax. The star symbol marks the 074--TC pair. The vertical dotted and horizontal dashed lines mark its angular separation and relative proper motion, respectively.
  Relative proper motions of comparison pairs include a correction for perspective effects.
  Black outlines identify the five pairs with
$|\Delta\boldsymbol{\mu}|\leq0.02662$~mas\,yr$^{-1}$
and $|\Delta\varpi_{\rm corr}|\leq0.01500$~mas.}
  \label{fig:theia}
\end{figure}

However, Kounkel et al.\cite{Kounkel2020} listed TC as a member of
the young association Theia 1651 based on Gaia DR2.
Figure~\ref{fig:theia}a shows the spatial distribution of
Theia~1651 members and their proper motions.
Both 074 and TC lie near the western edge of the association.
After accounting for the photocentric orbit, both the barycentric proper motion
and the parallax of 074 lie within the distribution of association members,
suggesting that 074 may also belong to Theia 1651.
Stars in the same association tend to share a common space motion.
Thus,
we investigated whether the nearly identical
proper motions of 074 and TC could be explained solely
by their possible membership in Theia~1651.

Figure~\ref{fig:theia}b shows the relative proper motions
of all 4095 pairs formed by the other 91 comparison stars with corrected parallaxes
as a function of angular separation, colour-coded
by the absolute parallax difference.
Without imposing any constraint on angular separation,
we selected pairs whose differences in both
parallax and proper motion are no larger than those between 074 and TC,
and found that only five of the 4095 pairs satisfy both criteria.
Among these pairs, the smallest angular separation
is about 193~arcsec, still 40 times that between 074 and TC.
These results show that such close comoving pairs are rare even within Theia~1651,
suggesting that membership in the same association alone is unlikely to explain
the small angular separation and the close agreement in proper motion
and parallax between 074 and TC.

We further explored whether the kinematics of Theia~1651
could provide an indirect constraint on the radial velocity of TC.
We examined the radial velocities of 21 association members (see Extended Data Figure~\ref{fig:group-rv}),
and found that six of them lie within $0.5^\circ$ of 074 and have a median radial velocity of $+32.5$~km\,s$^{-1}$.
Meanwhile,
the two closest of these six stars lie at angular separations of $0.232^\circ$ and $0.305^\circ$ from 074
and have parallaxes and proper motions similar to those of 074.
Their radial velocities of $+35.9\pm11.8$ and $+32.9\pm9.8$~km\,s$^{-1}$
are both consistent with the systemic velocity of 074 within $1.5\sigma$.
Thus,
if TC shares the motion of these nearby association members,
its radial velocity may also be close to the systemic velocity of 074.

\subsection{Stellar properties of the two sources}\label{sec:stars}\bodyslot

\begin{figure}[!htbp]
  \centering
  \includegraphics[width=1\linewidth]{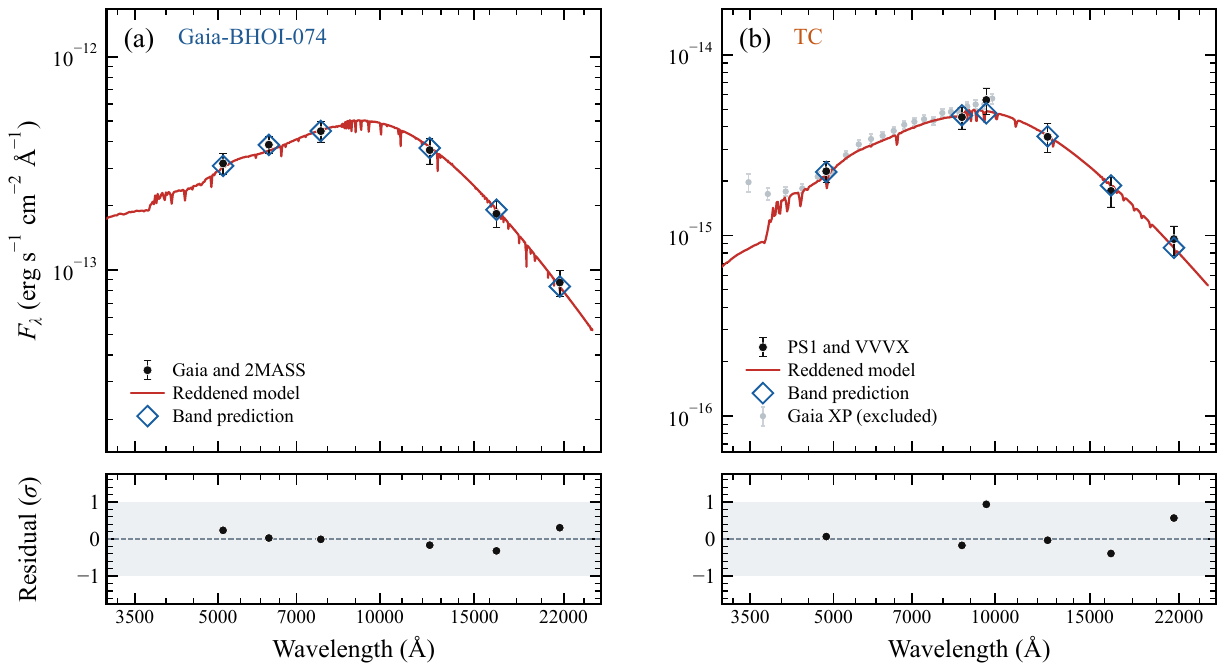}
  \caption{\textbf{Spectral energy distributions and fit residuals for 074 and TC.}
  Panel (a): Gaia and 2MASS photometry of 074.
  Panel (b): PS1 and VVVX photometry of TC.
  Black points and error bars show the observed fluxes and the $1\sigma$ uncertainties adopted in the fits. Red curves show representative model spectra after applying interstellar extinction. Open blue diamonds give the predicted fluxes in each passband.
  Grey points show the Gaia XP data excluded from the fit.
  The lower panels show the normalised residuals, $(F_{\rm obs}-F_{\rm model})/\sigma_F$. Grey shading indicates the $\pm1\sigma$ range.}
  \label{fig:sed}
\end{figure}

We investigated the stellar properties of the visible
component of 074 and TC using multi-band photometry,
spectroscopy and stellar evolutionary models.
The visible component of 074, BD$-14^\circ$~5027,
was previously classified as a B0.2 Ib supergiant \cite{Villasenor2021}.
We reanalysed the archival ISIS spectrum from the William Herschel Telescope (WHT) in this work.
By comparing the hydrogen, helium and silicon absorption
lines with a grid of TLUSTY stellar atmosphere models,
we found that the best-fitting model has an effective temperature
of 25000~K and a surface gravity of $\log g=3.00$ (see Extended Data~Figure~\ref{fig:wht}).
To determine the mass and age of the supergiant,
we fitted its spectral energy distribution (SED) using the above spectroscopic constraints and the \textit{Gaia} parallax.
Figure~\ref{fig:sed}a shows the SED of 074 from the optical to the near-infrared.
Assuming that the supergiant dominates the flux in these bands,
we fitted the \textit{Gaia} and 2MASS photometry.
The single-star evolutionary models give a present-day mass of about 28~$M_\odot$ and an age of $5.98^{+0.44}_{-0.72}$~Myr, consistent with the age of Theia~1651.

Because the RVS spectra of TC have low S/N, we used resolved photometry to constrain its temperature and luminosity.
The count ratios in some wavelength ranges of the \textit{Gaia} low-resolution spectra (XP) of TC
vary with scan direction (see Extended Data~Figure~\ref{fig:xp}),
suggesting possible contamination from 074.
Therefore, we excluded the XP spectra from our SED fit.
We subtracted the wings of the point spread function (PSF) of 074 from the Pan-STARRS1 (PS1) and VVVX images.
Figure~\ref{fig:sed}b shows the SED of TC constructed
from the six ground-based photometric measurements
and a representative model from the joint posterior.
We note that the effective temperature and extinction
are degenerate over this wavelength range, as a hotter
star with higher extinction can reproduce similar colours.
Because TC is a member of Theia 1651, we adopted the association age\cite{Kounkel2020} as a prior.
The fit gives an effective temperature of about 17800 K and a mass of $5.40^{+0.65}_{-0.75}$~$M_\odot$, indicating that TC is most likely a B-type main-sequence star (see Extended Data Table~\ref{table:074tc}).

Extended Data~Figure~\ref{fig:cmd} shows the dereddened colour--magnitude diagram (CMD) for 074, TC and 43 members of Theia 1651.
TC lies on the blue side of the main sequence,
close to the evolutionary tracks of stars with initial masses of $5$--$6\,M_\odot$,
consistent with our SED analysis.
The visible component of 074 is about five times
as massive as TC and has already evolved into a supergiant.
Its position in the CMD is consistent with single-star isochrones spanning ages of 3--10~Myr
and shows no obvious signature of binary interaction.

\section*{Discussion}\label{sec:discussion}

If TC and 074 are gravitationally bound, their three-dimensional relative speed
must be lower than the escape speed\cite{Gandhi2026}.
Assuming that the unseen companion contributes
negligibly to the observed flux, we combined the
mass of the supergiant with the \textit{Gaia}
astrometric mass function to derive a companion
mass of about $17\,M_\odot$.
Therefore,
the estimated total mass of the system is about $50\,M_\odot$,
corresponding to an escape speed of 3.04~km\,s$^{-1}$ at the projected separation of 9655~au.
The relative transverse speed of the two sources is 0.25~km~s$^{-1}$ at 2~kpc, only 8\% of the escape speed.
This implies that the radial velocity difference between the two sources must be less than
3.02~km\,s$^{-1}$ for them to remain gravitationally bound.
However, the current radial velocity measurements are not precise enough to test this condition.
Future multi-epoch high-resolution spectroscopy
could reduce the uncertainty in the radial velocity difference to below 1~km\,s$^{-1}$,
allowing us to test whether the system satisfies the velocity criterion for gravitational binding.

In a young association,
it is difficult to distinguish a wide companion from other comoving members
based on proper motion alone.
Some comparison pairs in Theia~1651 have even smaller relative proper motions than 074 and TC (Figure~\ref{fig:theia}b). 
However,
074 and TC have an exceptionally small angular separation,
far smaller than that of any comparison pair with similarly matched parallaxes and proper motions in Theia~1651.
Together with the low probability of a chance alignment with a field star,
this provides strong evidence that TC is a wide tertiary companion to 074.

Extended Data~Table~\ref{table:compar} compares the motion of
the outer star relative to the inner binary in 074, V404~Cygni and MWC~656.
For V404~Cygni, two sets of spatially resolved spectra
give a radial velocity for the tertiary consistent with the systemic velocity of the inner binary\cite{Burdge2024,Casares2019}.
For MWC~656, Gandhi et~al.\cite{Gandhi2026}
measured a radial-velocity difference of +4.0~$\pm$~3.7~km\,s$^{-1}$
between the neighbour and the inner binary.
The uncertainty is about 6.5 times the maximum difference allowed for binding.
Of the three systems, 074 has the lowest relative transverse speed
and the largest allowed difference in systemic radial velocity.
In addition,
the evolutionary state of the subgiant tertiary in V404~Cygni implies a system age of about 4~Gyr\cite{Burdge2024}.
By contrast, the visible supergiant in 074 has a single-star evolutionary age of only about 6~Myr.
If the unseen companion is a BH and TC remains
gravitationally bound, the young age of 074 would
make it particularly valuable for studying the early
evolution of massive triple systems,
and constraining the mass loss and natal kick associated with BH formation.

\begin{addendum}
\item[Data Availability]
The data underlying this work will be made publicly available upon publication.

\item[Code Availability]
The code used in this work will be made publicly available upon publication
and is available to editors and reviewers upon request.

\item This study is supported by the National Natural Science Foundation of China (Nos 12403035, 12225304 and 12288102), 
the CAS Project for Young Scientists in Basic Research (YSBR-148), the Yunnan Revitalization Talent Support Program (Yunling Scholar Project), the Yunnan Science and Technology Program (Nos 202501AS070005, 202605AS350010 and 202601BC070011), and the International Centre of Supernovae (ICESUN), Yunnan Key Laboratory of Supernova Research (No. 202505AV340004).
This work has made use of data from the European Space
Agency (ESA) mission \textit{Gaia}, processed by the Gaia
Data Processing and Analysis Consortium (DPAC).
We also acknowledge the use of data from VPHAS+, VVVX,
Pan-STARRS1, 2MASS and SDSS-V, as well as archival
spectra obtained with the William Herschel Telescope.

\item[Author Contributions]
Y.G. conceived the study, performed the data analyses
and wrote the manuscript.
B.W., J.L. and L.L. contributed to scientific discussions
and the interpretation of the results.
\end{addendum}

\clearpage
\begingroup
\renewcommand{\baselinestretch}{1.0}
\selectfont
\setlength{\parskip}{0pt}
\small
\hypersetup{urlcolor=black}
\bibliographystyle{naturemag}
\bibliography{references}
\endgroup

\clearpage
\begin{methods}\label{sec:methods}
\renewcommand{\baselinestretch}{1.0}
\selectfont
\subsection{Resolved imaging and epoch astrometry}\label{sec:imaging}
\bodyslot
The archival VST/VPHAS+ H\(\alpha\) and VISTA/VVVX \(J\)-band images both resolve 074 and TC (Figure~\ref{fig:imaging}).
We derived their relative position from our fits to the \textit{Gaia} epoch astrometry.
At the reference epoch J2017.5, TC is separated from the barycentre of the inner binary by $4.82746\pm0.00007$~\mbox{arcsec} at a position angle of $102.3604^\circ\pm0.0005^\circ$ east of north.
Gaia DR4 provides an NSS orbital solution for 074 and a six-parameter solution that includes pseudocolour for TC (Extended Data Table~\ref{table:solutions}).
To examine how the photocentric orbit affects the inferred proper motion of 074,
we selected the along-scan (AL) observations used in the Gaia global astrometric solution between October 2014 and October 2019\cite{Hernandez2026}.
After inverse-variance weighting of the CCD positions within each transit, the 736 measurements of 074 and 601 measurements of TC were combined into 83 and 71 transit-averaged positions, respectively.

We projected a five-parameter astrometric model onto each scan direction
and fitted the position, proper motion and annual parallax of each source independently.
We imposed no common distance or proper motion,
and fixed the effective wavenumber of each source at the value used by \textit{Gaia} for image localisation.
We then refitted the same observations, including
a Keplerian photocentric orbit for 074 alone.
We used the Thiele--Innes constants\cite{Arenou2026}
to project the orbit onto the sky and searched orbital
periods from 20 to 3200~d.
At each trial period, eccentricity and orbital phase,
we solved for the remaining parameters by linear
least squares.
The fitted period of $544.75\pm1.70$~d and eccentricity
of $0.473\pm0.049$ agree with previously reported
values\cite{GaiaCollaboration2026b,An2026}.

To account for transit-to-transit scatter not explained by the formal uncertainties,
we added the variance of an extra noise term (jitter) to the measurement variance of each transit.
Maximum-likelihood fitting gave jitter standard deviations of 0.031 and 0.035~mas for 074 and TC, respectively.
The catalogue and refitted parallaxes of both sources were corrected for the provisional zero-point offset in Gaia DR4\cite{Lindegren2026}, which is $-0.04744$~mas for 074 and $-0.05019$~mas for TC.
After parallel-transporting the proper-motion vector of TC along a great circle to the tangent plane of 074, we obtained the differences (TC minus 074)
\begin{equation}
\begin{aligned}
\Delta\mu_{\alpha^*} &= -0.0119\pm0.0128\;\mathrm{mas\,yr^{-1}},\\
\Delta\mu_{\delta} &= +0.0238\pm0.0096\;\mathrm{mas\,yr^{-1}},\\
\Delta\varpi_{\rm corr} &= +0.0150\pm0.0181\;\mathrm{mas}.
\end{aligned}
\label{eq1}
\end{equation}

Observations close in time may share calibration errors.
We used a grouped jackknife\cite{Efron1981} to estimate the covariance of the three differences in equation~(\ref{eq1}).
We merged and sorted the observations of both sources in time and started a new group whenever the interval between adjacent transits exceeded 1 d, which gave 31 groups.
For each jackknife realization, we removed one time group and refitted the two sources separately.
The correlation coefficient between the two proper-motion difference components, estimated from the jackknife replicates, is 0.157.
At a common distance of 2~kpc, the best-fitting proper-motion differences in equation~(\ref{eq1}) give a relative transverse speed of 0.252~km~s$^{-1}$.
Monte Carlo sampling from the two-dimensional Gaussian distribution of the two components, including their covariance, gives a central 68\% interval of 0.192--0.369~km~s$^{-1}$.
Because the catalogue and refitted solutions use the same Gaia observations, we used only the refitted values in the relative-motion analysis below.
\subsection{Radial velocities of the two sources}\label{sec:rv}
\bodyslot
An et al.~\cite{An2026} obtained a systemic radial
velocity of $+47.4\pm2.4\,{\rm km\,s^{-1}}$ for 074
by fitting the orbit to 19 RVS observations.
The value $+49.48\pm0.70$~km~s$^{-1}$ reported by Gaia from the same observations was used only for the perspective correction of proper motion.
Because blending of hydrogen Paschen lines with the Ca II infrared triplet in hot stars can bias radial velocities\cite{Blomme2026,Sartoretti2026,Blomme2023}, we remeasured the epoch radial velocities of 074 with different stellar atmosphere templates\cite{Lanz2007,Meszaros2024} and line windows.
With the shape and phase of the astrometric orbit fixed, the radial-velocity semi-amplitude is similar across stellar templates and fitting windows, whereas the systemic radial velocity is sensitive to the template and continuum normalisation.
Full-spectrum fits with hot-star templates give systemic radial velocities of about 25--31~km~s$^{-1}$, while fits to Pa13, Pa14 and Pa15 separately give about 40--42~km~s$^{-1}$.
Given the uncertainty in the absolute velocity zero point,
we adopted the systemic velocity reported by
An et~al.\cite{An2026} for comparison.

Of the 26 RVS transits of TC, 20 have radial-velocity measurements and 11 are flagged as valid (Figure~\ref{fig:rv}a).
Gaia used an 8500 K template and combined the cross-correlation functions of the 20 transits, including eight deblended observations, to obtain the catalogue radial velocity\cite{Sartoretti2026}.
The S/N of each transit is the median of the flux-to-error ratio over valid pixels.
We fitted a quadratic continuum over 846.55--869.50 nm, excluding bad pixels and the diffuse interstellar band at 861.65--863.10 nm.
The 26 normalised spectra were combined by inverse-variance weighting on the original Gaia wavelength grid.
We estimated flux errors by bootstrap resampling, treating each observing day as the resampling unit\cite{Efron1981}, with 500 resamples (Figure~\ref{fig:rv}b).

To measure the radial velocity of TC, we tested eight TLUSTY and BOSZ templates\cite{Lanz2007,Meszaros2024} one at a time.
For each template, we jointly fitted the 26 epoch spectra.
We assumed a constant radial velocity and a non-negative line-depth scaling factor across epochs and fitted the continuum separately for each epoch.
The velocity search covered $-800$ to $+800$~km~s$^{-1}$ in steps of 2~km~s$^{-1}$.
To assess the global significance of the strongest
match, we performed a blockwise sign-flip
test\cite{Winkler2014}.
In each of 1400 trials, we randomly reversed the
signs of the residuals by observing day, repeated
the full search and recorded the maximum normalised
matched-filter statistic $Z$.
The observed maximum of $Z=4.072$ was not
statistically significant (global $p=0.353$).
\clearpage
\subsection{Probability of a chance alignment with a field star}\label{sec:probability}
\bodyslot
To estimate the probability of a chance alignment
with a field star, we selected \textit{Gaia} DR4 stars
within $0.5^\circ$ of 074 as a comparison sample.
Sources within 4.82746~\mbox{arcsec} were excluded so that TC was not included in the comparison sample.
We required $G<15$, at least nine visibility periods, an available parallax zero-point correction, a parallax uncertainty below 0.05~mas and uncertainties below 0.04~mas~yr$^{-1}$ in both proper-motion components.
The corrected parallax of a comparison star had to agree with that of 074 within $3\sigma$, where $\sigma$ is the square root of the sum of the two parallax variances.

Outer orbital motion also gives bound companions different proper motions.
Following the selection method for wide binaries\cite{ElBadry2021}, we set the proper-motion matching range using the relative proper motion expected for a circular orbit at the projected separation of 074 and TC.
With a total mass of 50.12~$M_\odot$ and the zero-point-corrected parallax from the refit of 074, the corresponding circular-orbit relative proper motion is $\mu_{\rm circ}=0.22562$~mas~yr$^{-1}$, about 8.5 times the measured relative proper motion of 0.0266~mas~yr$^{-1}$.
To apply the perspective correction, we projected the space velocity of 074 onto the tangent plane of each comparison star and computed the expected proper motion at the distance of 074\cite{ElBadry2019}.
The difference $\Delta\boldsymbol{\mu}$ between the measured and expected proper motions must satisfy
\begin{equation}
|\Delta\boldsymbol{\mu}|\le\mu_{\rm circ}+\sigma_\parallel,
\label{eq2}
\end{equation}
where $\sigma_\parallel$ is the combined standard error
along $\Delta\boldsymbol{\mu}$. We added the astrometric
covariance matrices of both sources in a common tangent
plane and took the square root of the variance projected
along $\Delta\boldsymbol{\mu}$.

Let $\Omega_c$ be the solid angle of the comparison field and $N$ the number of stars satisfying the criteria.
The surface density of matching stars is $\Sigma=N/\Omega_c$.
If matching stars follow a locally homogeneous Poisson process, the probability of finding at least one match within a radius $\theta$ of 074 is
\begin{equation}
P_{\rm chance}(<\theta)=1-\exp\left[-\Sigma\,\Omega(\theta)\right],
\label{eq3}
\end{equation}
where $\Omega(\theta)$ is the solid angle of the search area.
Extended Data Figure~\ref{fig:chance} shows the chance-alignment probability for fixed cuts.
We converted the two-sided 95\% Poisson confidence interval for the match count\cite{Garwood1936} into a surface-density interval and then into a probability interval using equation~(\ref{eq3}).
To test the effect of known associations and clusters on the surface-density estimate, we removed stars listed in the member catalogues of Kounkel et al.\cite{Kounkel2020} and Hunt and Reffert\cite{Hunt2024}.
The number of matches fell from 38 to 32, and the chance-alignment probability within 4.827~\mbox{arcsec} fell from $2.73\times10^{-4}$ to $2.30\times10^{-4}$.

\subsection{Kinematics of Theia 1651}\label{sec:kinematics}
\bodyslot
Kounkel et al.\cite{Kounkel2020} identified 94 members of Theia 1651 using Gaia DR2.
We first cross-matched the Gaia DR2 members with Gaia DR3 and then with Gaia DR4.
We required angular separations below 100~mas in both matches and a DR4 \texttt{probable\_match} flag of true.
All 94 stars have unique counterparts.
Of the 93 members other than TC (Figure~\ref{fig:theia}a), two lack parallax zero-point estimates.
The remaining 91 stars serve as comparison stars and form 4095 comparison pairs (Figure~\ref{fig:theia}b).

Even stars with the same space velocity can have different proper motions when observed in different directions\cite{ElBadry2019}.
To correct for this perspective effect, we computed the expected proper motion in the direction of each comparison star from the space velocity and parallax of 074.
We subtracted the expected values from the measured proper motions, parallel-transported the residual proper-motion vectors along great circles to the tangent plane of 074, and formed differences pair by pair.
Using the measured magnitude of the relative proper motion and the absolute parallax difference of 074 and TC as thresholds, we selected comparison pairs with $|\Delta\boldsymbol{\mu}|\leq0.02662$~mas~yr$^{-1}$ and $|\Delta\varpi_{\rm corr}|\le0.01500$~mas, without an angular-separation cut.
Only five of the 4095 pairs (0.122\%), involving seven stars, satisfy the criteria.

To indirectly constrain the radial velocity of TC,
we analysed the available spectra of Theia~1651
members from \textit{Gaia} RVS, SDSS-V/BOSS and
APOGEE\cite{Blomme2026,Sartoretti2026,SDSSCollaboration2026}.
We checked the consistency of RVS velocities across wavelength bands and observing days, and the effect of deblended transits.
For BOSS, we required the fibre centre to be within 0.8~\mbox{arcsec} of the target and the median per-pixel S/N in 600--680 nm to exceed 10.
We fitted multiple absorption-line windows jointly with synthetic templates.
We removed stars with significantly variable radial velocities or inconsistent velocities between instruments, leaving 21 members (Extended Data Figure~\ref{fig:group-rv}).

All velocity errors were combined in quadrature.
For the three stars with Gaia catalogue radial velocities, we added a 3~km~s$^{-1}$ systematic uncertainty to the formal uncertainty.
For the other 18 stars, the radial velocities were remeasured from the BOSS spectra.
The single-epoch uncertainty includes the fit error, an additional 8~km~s$^{-1}$ error, half of the velocity difference obtained by changing the line window, and half of the difference obtained by changing the spectral template, as separate terms.
Multi-epoch velocities were combined by inverse-variance weighting, and their uncertainties were inflated according to the scatter between epochs where necessary.
The final BOSS uncertainties include an additional 5~km~s$^{-1}$ systematic uncertainty.
When comparing with 074, we combined the errors of both sources and did not include the velocity zero-point systematic uncertainty of 074 or possible velocity shifts from binary orbital motion.
\subsection{Resolved photometry}\label{sec:photometry}
\bodyslot
The SED fit for 074 uses Gaia $G$, $G_{\rm BP}$, $G_{\rm RP}$ and 2MASS $J$, $H$, $K_s$ photometry\cite{Skrutskie2006}.
The formal uncertainties of the Gaia photometry are all below 0.002~mag (Extended Data Table~\ref{table:solutions}).
To account for additional systematic uncertainty, we followed the approach of El-Badry et al.\cite{ElBadry2023}.
We adopted effective photometric uncertainties of 0.10, 0.12 and 0.12~mag for the three Gaia bands and 0.15~mag for all three 2MASS bands.

In the Gaia $G$ band, the flux of 074 is about 110 times that of TC.
To reduce contamination of the TC photometry by the wings of the bright star, we masked the saturated core and bad pixels in the PS1\cite{Chambers2016} and VVVX\cite{Saito2024} images.
We fitted a Moffat PSF\cite{Moffat1969} to 074 using unsaturated pixels and simultaneously fitted neighbouring stars and the local background\cite{Ginski2014,Lachapelle2015}.
We subtracted the PSF wings of 074 and the flux from the neighbouring stars.
We then selected an aperture radius between 0.70 and 1.40~\mbox{arcsec} from the full width at half maximum (FWHM) of field stars in each frame and measured TC and the calibrators with the same aperture.
We also performed simultaneous PSF fitting of 074 and TC.
In the six bands, the largest difference between the two methods is 0.061~mag, smaller than the photometric uncertainty in each band.
The SED fit for TC uses the aperture photometry (Extended Data Table~\ref{table:solutions}), and its uncertainties include background noise, zero-point calibration, frame-to-frame scatter and uncertainty in the wing subtraction.

To test whether flux contamination from 074 affects the Gaia low-resolution XP spectra\cite{DeAngeli2026} of TC, we projected the angular-separation vector from 074 to TC onto the scan direction.
This gives $\Delta\mathrm{AL}=\theta\cos(\psi-\mathrm{PA})$,
where $\theta$ is the angular separation, $\psi$ is
the \textit{Gaia} scan position angle and $\mathrm{PA}$
is the position angle of TC relative to 074, both
measured east of north.
The count ratios of 350--390 to 440--490 nm in BP and of 630--680 to 730--880 nm in RP both correlate with $\Delta\mathrm{AL}$, with Spearman rank correlation coefficients of $-0.83$ and $+0.68$, respectively (Extended Data Figure~\ref{fig:xp}).
Given the possible flux contamination and calibration effects, the TC SED fit uses only PS1 $g$, $z$, $y$ and VVVX $J$, $H$, $K_s$ photometry together with the Gaia parallax.

\subsection{Determination of stellar parameters}\label{sec:parameters}
\bodyslot
To constrain the effective temperature and surface gravity of the visible supergiant in 074, we combined three 450 s exposures obtained with the blue arm of WHT/ISIS on 6 July 2012.
The observations with the R600B grating provided
a resolving power of $R\approx3600$ at 4500~\AA,
and TC was outside the slit.
We selected hydrogen, helium and silicon absorption lines that are sensitive to temperature and surface gravity\cite{Wessmayer2022}.
We compared the normalised observed spectrum with solar-metallicity TLUSTY synthetic spectra\cite{Lanz2007} in 12 spectral regions (1077 pixels in total; Extended Data Figure~\ref{fig:wht}).
The best-fitting grid model ($T_{\rm eff}=25000$ K, $\log g=3.00$) gives an rms of the normalised flux residuals of 0.02094.
The reference spectrum interpolated at the marginal
posterior medians of $T_{\rm eff}$ and $\log g$
from the SED fit gives an rms of 0.02124.
We used Gaussian prior distributions centred on the best-fitting grid model for $\log_{10}(T_{\rm eff}/\mathrm{K})$ and $\log g$, with empirical widths of 0.052 and 0.40 dex because the models do not reproduce all line profiles simultaneously.

To estimate the masses and ages of the supergiant and TC, we used Bayesian inference to fit their six-band photometry and Gaia parallaxes separately.
Both fits used solar-metallicity MESA Isochrones and Stellar Tracks (MIST) v1.2 single-star evolutionary tracks\cite{Dotter2016,Choi2016} with an initial rotation rate of 40\% of the critical rate.
The supergiant spectra are drawn from the TLUSTY (MAST NLTE-OBGRID)\cite{Bohlin2022} grid, and the TC spectra from the ATLAS9 (CK04)\cite{Castelli2004} grid.
For each track point, we selected the synthetic spectrum according to its effective temperature and surface gravity.
We scaled the spectrum by the square of the ratio of stellar radius to distance, applied interstellar extinction with the Fitzpatrick law\cite{Fitzpatrick1999} and integrated over the filter response curves to obtain synthetic photometry.

Distances and interstellar extinction were fitted separately for the two sources.
After adding an extra calibration uncertainty, the zero-point-corrected Gaia DR4 catalogue parallaxes used in this stellar-parameter fit are $0.50159\pm0.03170$~mas for 074 and $0.51193\pm0.03594$~mas for TC.
We used Gaussian likelihoods for the photometry and parallax and a power-law prior on initial mass consistent with the high-mass end of the Kroupa initial mass function\cite{Kroupa2001}, $p(M_{\rm init})\propto M_{\rm init}^{-2.3}$.
Track points were weighted by the initial-mass grid spacing and the evolutionary residence time\cite{Schneider2014}.
The distance priors were uniform between 0.8 and 5.5~kpc for both sources.
For both sources, we adopted independent uniform
priors on $A_V$ and $R_V$ over the ranges
2--7~mag and 2.5--5.5, respectively.
Because TC is a member of Theia 1651, we adopted a Gaussian prior on $\log_{10}(t/\mathrm{yr})$ with a mean of 6.77 and a standard deviation of 0.23 from the association age\cite{Kounkel2020}.
We did not apply the Theia 1651 age prior to the supergiant.
Extended Data Table~\ref{table:074tc} lists the marginal posterior medians and central 68\% credible intervals for all parameters.

Figure~\ref{fig:sed}a uses a representative model on the supergiant track (27.82~$M_\odot$, 27362 K, $\log g=3.208$), and Figure~\ref{fig:sed}b uses a representative sample from the joint posterior of TC.
The flux residuals of both sources are within $\pm1\sigma$ in every band.
Assuming independent photometric uncertainties, the $\chi^2$ values from the six photometric bands are 0.278 for 074 and 1.39 for TC.
To test the sensitivity of the TC mass to the XP spectrum, we added XP fluxes in seven wavelength intervals within the ranges 425--575 and 875--940 nm to the existing data and included the covariance between intervals.
The median TC mass increases by only 0.20~$M_\odot$.

\subsection{Colour--magnitude diagram of Theia 1651}\label{sec:cmd}
\bodyslot
To compare the evolutionary states of the visible supergiant in 074, TC and the members of Theia 1651, we constructed a dereddened CMD (Extended Data Figure~\ref{fig:cmd}).
The parent sample contains 93 comparison stars.
We required a corrected-parallax S/N above 10, flux S/N of at least 20, 10 and 10 in $G$, $G_{\rm BP}$ and $G_{\rm RP}$, and $\texttt{astrometric\_gof\_al}\le3$.
We also required GSP-Phot extinction estimates\cite{Creevey2026},
positions within the G-Tomo footprint\cite{Vergely2022},
converged Bayestar19 extinction profiles and distance
moduli within the reliable range of the Bayestar19
dust map\cite{Green2019}.
Applying all these conditions left 58 stars.
Both dust maps were used only for sample selection.

To remove possible field-star contamination, we followed
Kuhn et al.\cite{Kuhn2019} and iteratively computed
inverse-variance-weighted medians of the parallax and
the two proper-motion components.
The uncertainty in the weighted median parallax was
estimated from 60000 bootstrap resamples incorporating
Gaussian perturbations of the individual parallaxes.
We rejected stars whose corrected parallaxes differed
from the median by more than three times the quadrature
sum of the individual and median parallax uncertainties.
Stars were also rejected if either proper-motion component
deviated from the median by more than five times the
robust standard deviation (1.4826 times the median
absolute deviation) of that component.
We repeated the procedure until the sample stopped
changing, leaving 43 stars.
The selection did not use colour or distance from
the isochrones.

We estimated distances by inverting the zero-point-corrected
\textit{Gaia} DR4 catalogue parallaxes.
We combined the GSP-Phot extinction and reddening with the photometry to derive the dereddened absolute $G$ magnitude and intrinsic colour.
The distances of 074 and TC are 1.994 and 1.953~kpc, respectively.
To test the effect of extinction on the positions of the two sources, we also computed $A_G$ and $E(G_{\rm BP}-G_{\rm RP})$ from SED posterior samples and the Gaia DR4 v3.5 passbands\cite{ESA2026}.
On the zero-point system of these passbands, the $G$, $G_{\rm BP}$ and $G_{\rm RP}$ magnitudes of both sources were corrected by +0.0036, +0.0060 and 0~mag, respectively.
MIST evolutionary tracks and isochrones in the Gaia EDR3 photometric system\cite{Choi2016} are used for approximate comparison in the figure.

\subsection{System mass and constraints on gravitational binding}\label{sec:binding}
\bodyslot
To estimate the maximum relative speed allowed if 074 and TC are gravitationally bound, we first determined the total mass of the system.
If the luminosity of the unseen companion is negligible, the photocentric orbit approximates the orbit of the supergiant around the barycentre of the inner binary\cite{Shahaf2019}.
The astrometric mass function is
\begin{equation}
f_{\rm ast}=\frac{M_2^3}{(M_1+M_2)^2},
\label{eq4}
\end{equation}
where $M_1$ and $M_2$ are the masses of the supergiant and the unseen companion.
Gaia DR4\cite{GaiaCollaboration2026b} gives $f_{\rm ast}=2.414^{+0.271}_{-0.237}$~$M_\odot$.
Using the covariance matrix of the orbital solution, we sampled the parallax, the angular semimajor axis of the photocentric orbit and the period jointly from a Gaussian distribution.
We calibrated the resulting mass-function distribution
to match the 16th, 50th and 84th percentiles reported
in the catalogue.
We sampled the supergiant mass and distance from their joint posterior.
We treated the statistical parallax uncertainty as a shared component of the SED fit and the mass function to approximately retain their correlation.
For each sample, we solved equation~(\ref{eq4}) for the unseen-companion mass, drew a TC mass independently and summed the three masses.
Four million Monte Carlo samples give an unseen-companion mass of $16.95^{+1.41}_{-1.25}$~$M_\odot$ and a total mass of $50.12^{+4.31}_{-3.54}$~$M_\odot$.

The orbital scale of the inner binary is much smaller than the projected separation of 074 and TC, so the inner binary can be treated as a point mass.
For a total mass $M$, projected separation $s$ and line-of-sight separation $z$, the two-body binding condition\cite{Gandhi2026} requires
\begin{equation}
v_\perp^2+(\Delta\gamma)^2<\frac{2GM}{\sqrt{s^2+z^2}},
\label{eq5}
\end{equation}
where $v_\perp$ is the relative transverse speed and $\Delta\gamma$ is the difference between the systemic radial velocities of 074 and TC.
With $s=9655$~au and $v_\perp=0.252$~km~s$^{-1}$ fixed, the median escape speed at $z=0$ is 3.035~km~s$^{-1}$, with a central 68\% interval of 2.926--3.163~km~s$^{-1}$.
The median upper limit from equation~(\ref{eq5}) is $|\Delta\gamma|_{\max}=3.024$~km~s$^{-1}$, with a central 68\% interval of 2.915--3.152~km~s$^{-1}$.
The quoted uncertainties include only the total-mass uncertainty.
For example, if $|\Delta\gamma|=1$~km~s$^{-1}$, the line-of-sight separation must be less than about 0.40~pc.

\end{methods}
\clearpage
\renewcommand{\baselinestretch}{1.0}
\selectfont
\section*{Extended Data}\nopagebreak
\setcounter{figure}{0}
\setcounter{table}{0}
\renewcommand{\theHfigure}{extended.\arabic{figure}}
\renewcommand{\theHtable}{extended.\arabic{table}}
\renewcommand{\figurename}{Extended Data Figure}
\renewcommand{\tablename}{Extended Data Table}

\begin{table}[!htbp]
  \footnotesize
  \caption{\textbf{Observations and astrometric solutions for 074 and TC}}\label{table:solutions}
  \renewcommand{\arraystretch}{1.18}
  \setlength{\tabcolsep}{2pt}
  \begin{tabular*}{\linewidth}{@{\extracolsep{\fill}}lcc@{}}
  \toprule
  \textbf{Observable} & \textbf{Gaia-BHOI-074} & \textbf{TC} \\\midrule
  Gaia DR4 source ID & 4104288482014341760 & 4104288481998191744 \\
  Right ascension, $\alpha$ ($^{\circ}$) & $275.94698841$ & $275.94834036$ \\
  Declination, $\delta$ ($^{\circ}$) & $-14.33101128$ & $-14.33129833$ \\
  $G$ (mag) & $9.5269 \pm 0.0004$ & $14.6262 \pm 0.0003$ \\
  $G_{\rm BP}$ (mag) & $10.2764 \pm 0.0014$ & $15.394 \pm 0.017$ \\
  $G_{\rm RP}$ (mag) & $8.6299 \pm 0.0013$ & $13.572 \pm 0.015$ \\
  \midrule
  \textbf{Ground photometry (mag)} & \textbf{2MASS} & \textbf{PS1 / VVVX} \\\midrule
  $g$ & --- & $15.78 \pm 0.14$ \\
  $z$ & --- & $13.76 \pm 0.15$ \\
  $y$ & --- & $13.30 \pm 0.18$ \\
  $J$ & $7.33 \pm 0.15$ & $12.30 \pm 0.20$ \\
  $H$ & $6.97 \pm 0.15$ & $12.01 \pm 0.20$ \\
  $K_{\rm s}$ & $6.72 \pm 0.15$ & $11.63 \pm 0.20$ \\
  Gaia radial velocity (km s$^{-1}$) & $+49.48 \pm 0.70$ & $+110.39 \pm 37.44$ \\
  Adopted systemic velocity (km s$^{-1}$) & $+47.4 \pm 2.4^{a}$ & --- \\
  \midrule
  \textbf{Gaia DR4 solution} & \textbf{NSS orbit} & \textbf{Six-parameter fit} \\\midrule
  Corrected parallax (mas) & $0.5016 \pm 0.0144$ & $0.5119 \pm 0.0222$ \\
  $\mu_{\alpha *}$ (mas yr$^{-1}$) & $-0.6323 \pm 0.0090$ & $-0.6390 \pm 0.0126$ \\
  $\mu_\delta$ (mas yr$^{-1}$) & $-2.3723 \pm 0.0070$ & $-2.3435 \pm 0.0106$ \\
  \midrule\addlinespace[3pt]
  \textbf{Epoch astrometry fits} & \textbf{\shortstack{Photocentric orbit and\\centre-of-mass motion}} & \textbf{Five-parameter fit} \\\midrule
  Corrected parallax (mas) & $0.4989 \pm 0.0162$ & $0.5139 \pm 0.0155$ \\
  $\mu_{\alpha *}$ (mas yr$^{-1}$) & $-0.6252 \pm 0.0111$ & $-0.6371 \pm 0.0088$ \\
  $\mu_\delta$ (mas yr$^{-1}$) & $-2.3684 \pm 0.0082$ & $-2.3445 \pm 0.0084$ \\
  \botrule
  \end{tabular*}
  \begin{tablenotes}\item[]
  Positions are given in the International Celestial Reference System at epoch J2017.5 from our fits to the epoch astrometry. All parallaxes include a zero-point correction. Gaia photometric uncertainties are formal catalogue errors. The 2MASS uncertainties are the effective errors used in the fit.
  PS1 $g$, $z$ and $y$ magnitudes are on the AB system. The 2MASS and VVVX $J$, $H$ and $K_{\rm s}$ magnitudes are on the Vega system.
  Dashes indicate entries not used. The Gaia catalogue radial velocities are the systemic velocity from the orbital solution for 074 and the combined velocity for TC. NSS denotes a non-single-star solution.\par
  \textsuperscript{a}~Figure~\ref{fig:rv} and Extended Data Figure~\ref{fig:group-rv} use the systemic velocity from An et al.\cite{An2026}
  \end{tablenotes}
\end{table}

\clearpage
\begin{table}[!htbp]
  \small
  \caption{\textbf{Stellar parameters of the supergiant in 074 and TC}}\label{table:074tc}
  \renewcommand{\arraystretch}{1.96}
  \setlength{\tabcolsep}{2pt}
  \begin{tabular*}{\linewidth}{@{\extracolsep{\fill}}lcc@{}}
  \toprule
  \textbf{Parameter} & \textbf{074 supergiant} & \textbf{TC} \\\midrule
  $M/M_\odot$ & $27.8^{+3.1}_{-1.6}$ & $5.40^{+0.65}_{-0.75}$ \\
  $M_{\rm init}/M_\odot$ & $30^{+4}_{-2}$ & $5.40^{+0.65}_{-0.75}$ \\
  $T_{\rm eff}$ (K) & $27400^{+1800}_{-700}$ & $17800^{+1200}_{-1500}$ \\
  $R/R_\odot$ & $21.55^{+0.89}_{-2.04}$ & $2.87^{+0.28}_{-0.20}$ \\
  $\log_{10}(L/L_\odot)$ & $5.377^{+0.094}_{-0.066}$ & $2.850^{+0.173}_{-0.228}$ \\
  $\log g$ (cgs) & $3.23^{+0.08}_{-0.05}$ & $4.27^{+0.02}_{-0.04}$ \\
  $A_V$ (mag) & $4.70^{+0.10}_{-0.20}$ & $4.64^{+0.27}_{-0.36}$ \\
  $R_V$ & $4.20^{+0.80}_{-0.80}$ & $3.69^{+0.94}_{-0.71}$ \\
  $d$ (kpc) & $1.98^{+0.13}_{-0.12}$ & $1.95^{+0.14}_{-0.13}$ \\
  $t$ (Myr) & $5.98^{+0.44}_{-0.72}$ & $5.42^{+4.13}_{-2.51}$ \\
  \botrule
  \end{tabular*}
  \begin{tablenotes}\item[]
Values are marginal posterior medians with central 68\% credible intervals.
  \end{tablenotes}
\end{table}

\clearpage
\begin{figure}[!htbp]
  \centering
  \includegraphics[width=.90\linewidth]{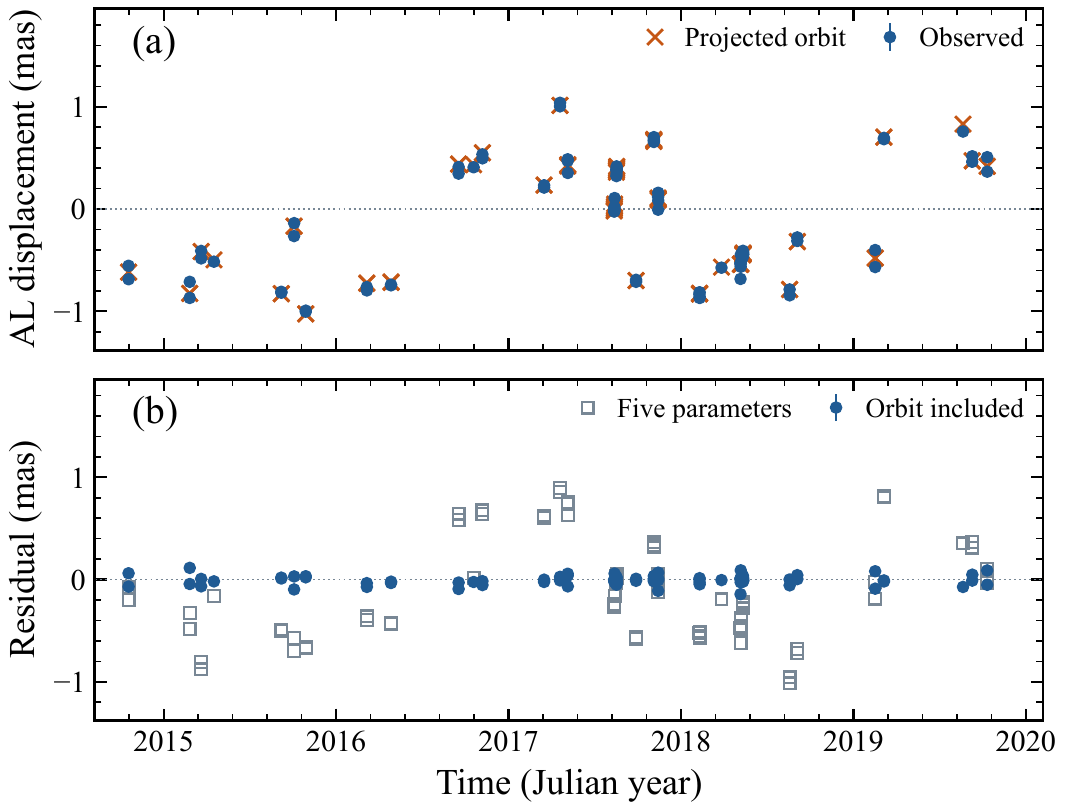}
  \caption{\textbf{Along-scan astrometry and fit residuals for 074.}
  Panel (a): Along-scan (AL) displacements after subtracting the position and proper motion of the centre of mass and annual parallax. Blue points show the measurements and orange crosses the projection of the photocentric orbit onto the scan direction.
  Panel (b): Observed minus calculated displacements (O$-$C) for the five-parameter model (open grey squares) and the model including the photocentric orbit (blue points). Error bars include the excess scatter between transits.}
  \label{fig:al}
\end{figure}

\clearpage
\begin{figure}[!htbp]
  \centering
  \includegraphics[width=.93\linewidth]{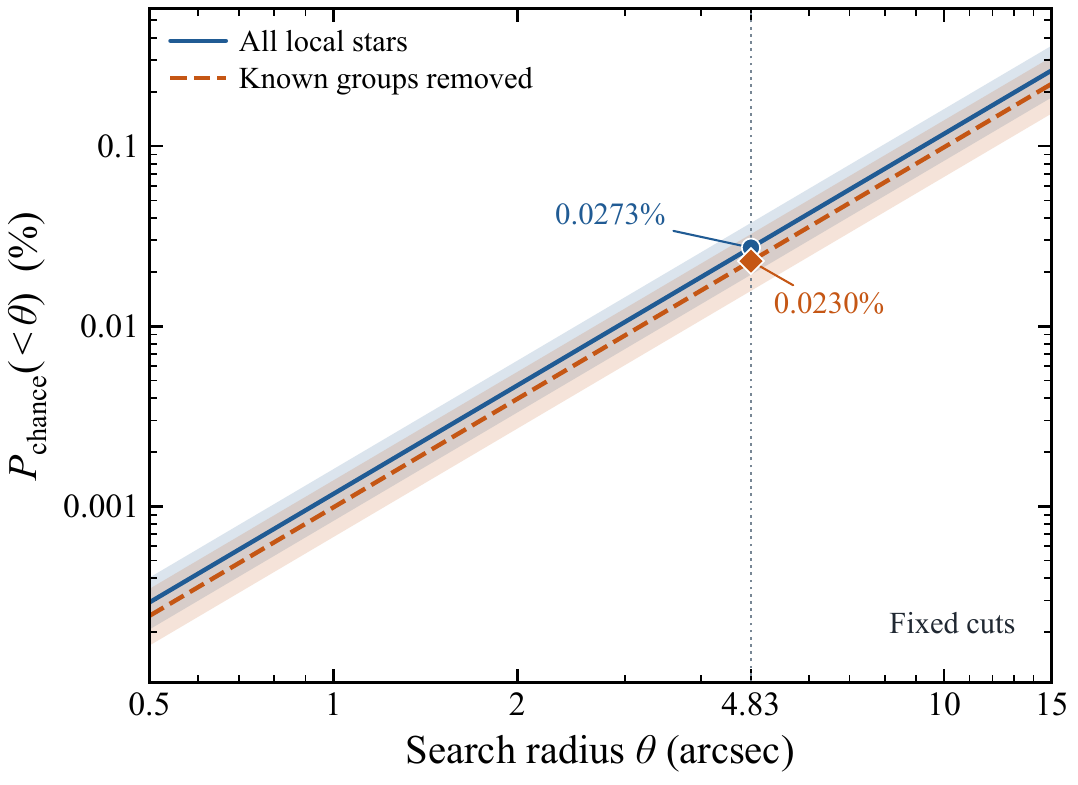}
  \caption{\textbf{Probability of a chance astrometric match near 074.}
  The solid blue and dashed orange curves show the probabilities calculated from equation~(\chanceeq) using all comparison stars and after excluding known association and cluster members, respectively.
  Shaded bands indicate 95\% confidence intervals from Poisson counting uncertainties alone.
The vertical dotted line marks the angular separation between 074 and TC ($4.827^{\prime\prime}$).}
  \label{fig:chance}
\end{figure}

\clearpage
\begin{figure}[!htbp]
  \centering
  \includegraphics[width=1\linewidth]{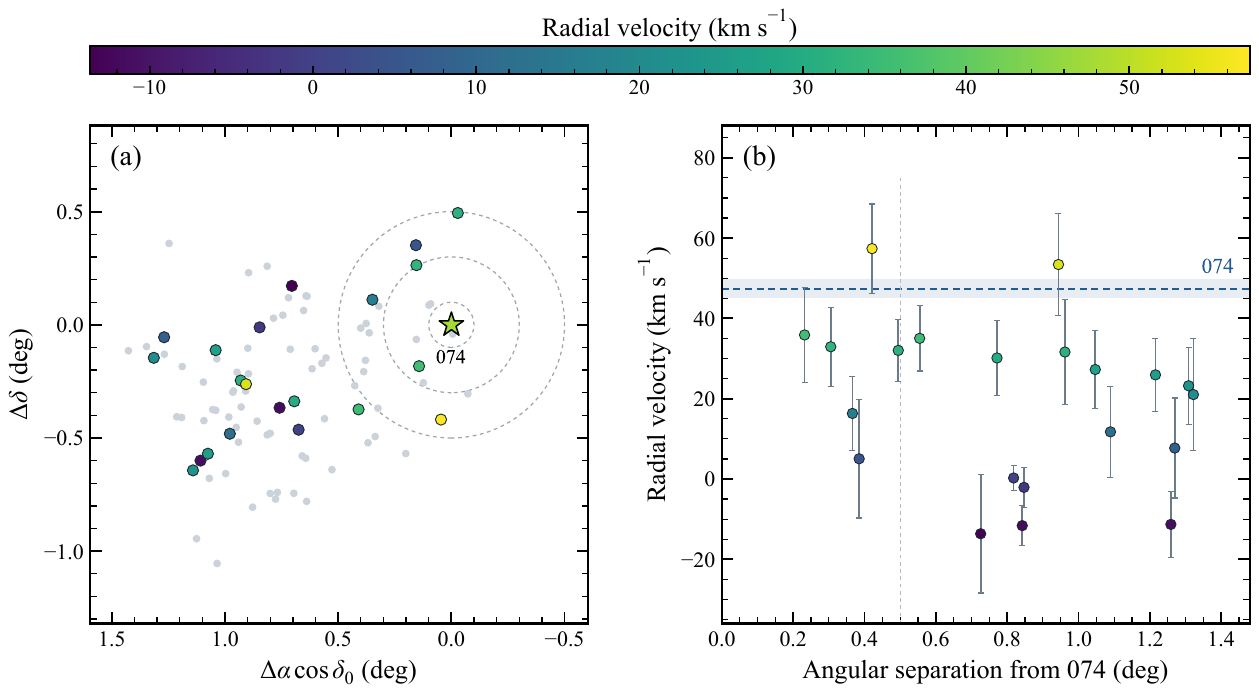}
  \caption{\textbf{Radial velocities of Theia~1651 members.}
  Panel (a): Sky distribution of the 21 members with reliable
radial velocities, colour-coded by radial velocity.
The star marks 074, and grey points indicate the remaining
comparison stars. Dashed circles have radii of $0.1^\circ$,
$0.3^\circ$ and $0.5^\circ$.
Panel (b): Radial velocity versus angular separation from 074.
Error bars show $1\sigma$ uncertainties, including statistical
and systematic errors. The dashed blue line and light blue
band show the systemic velocity of 074 and its $\pm1\sigma$
interval\cite{An2026}. The vertical dashed line marks
$0.5^\circ$. Both panels share the same colour scale.}
  \label{fig:group-rv}
\end{figure}

\clearpage
\begin{figure}[!htbp]
  \centering
  \includegraphics[width=1\linewidth]{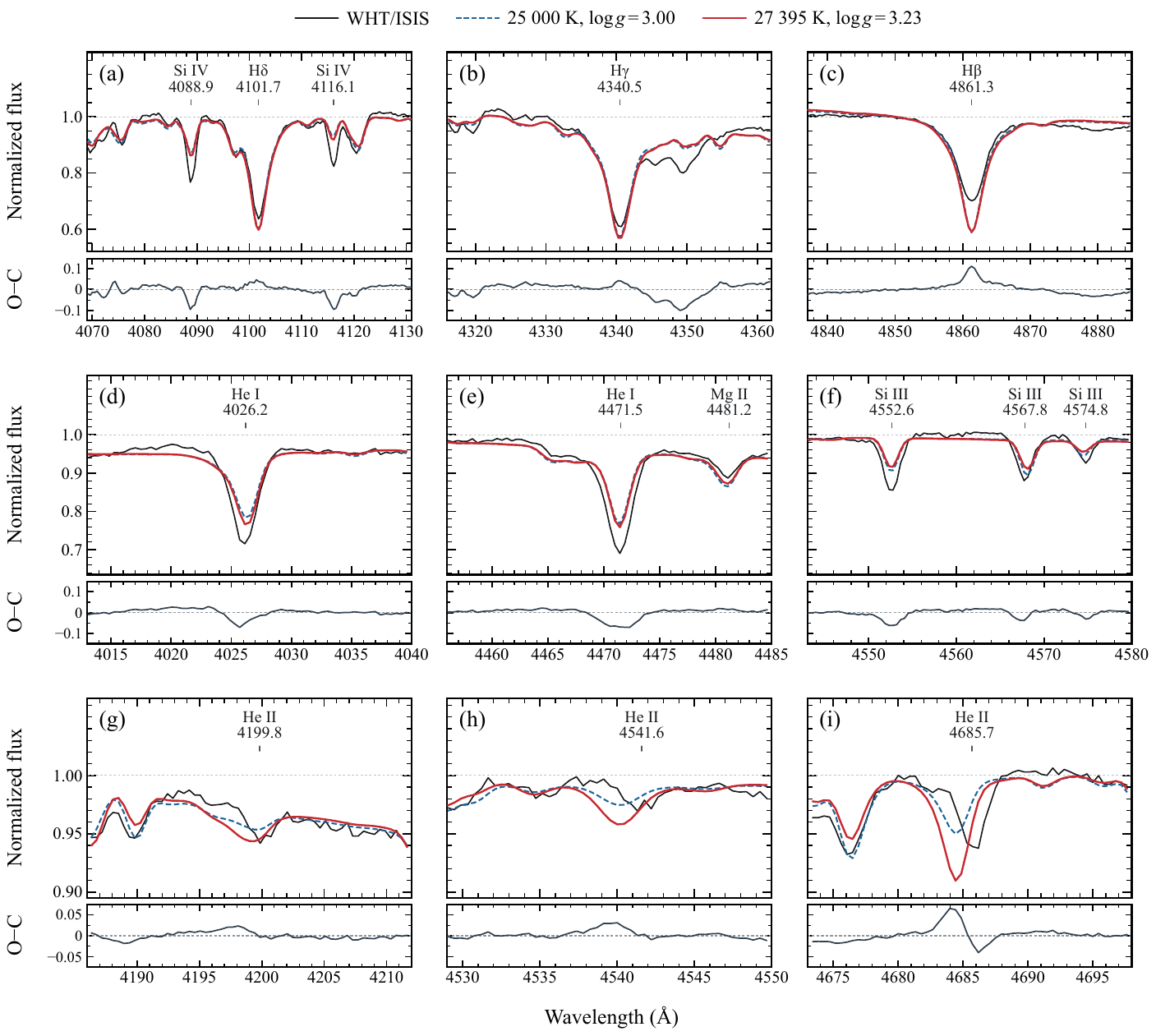}
  \caption{\textbf{WHT/ISIS blue-arm spectrum of the supergiant in 074 and TLUSTY models.}
  Panels (a)--(c): Balmer absorption lines and neighbouring features.
  Panels (d)--(f): He\,\textsc{i}, Mg\,\textsc{ii} and Si\,\textsc{iii} absorption lines.
  Panels (g)--(i): He\,\textsc{ii} absorption lines.
  The black curve shows the normalised spectrum obtained by combining three exposures.
 The dashed blue curve shows the best-fitting grid model,
and the red curve shows the model interpolated at the
marginal posterior medians of $T_{\rm eff}$ and $\log g$
from the SED fit. The lower panels show the observed
spectrum minus the red model ($\mathrm{O-C}$).}
  \label{fig:wht}
\end{figure}

\clearpage
\begin{figure}[!htbp]
  \centering
  \includegraphics[width=1\linewidth]{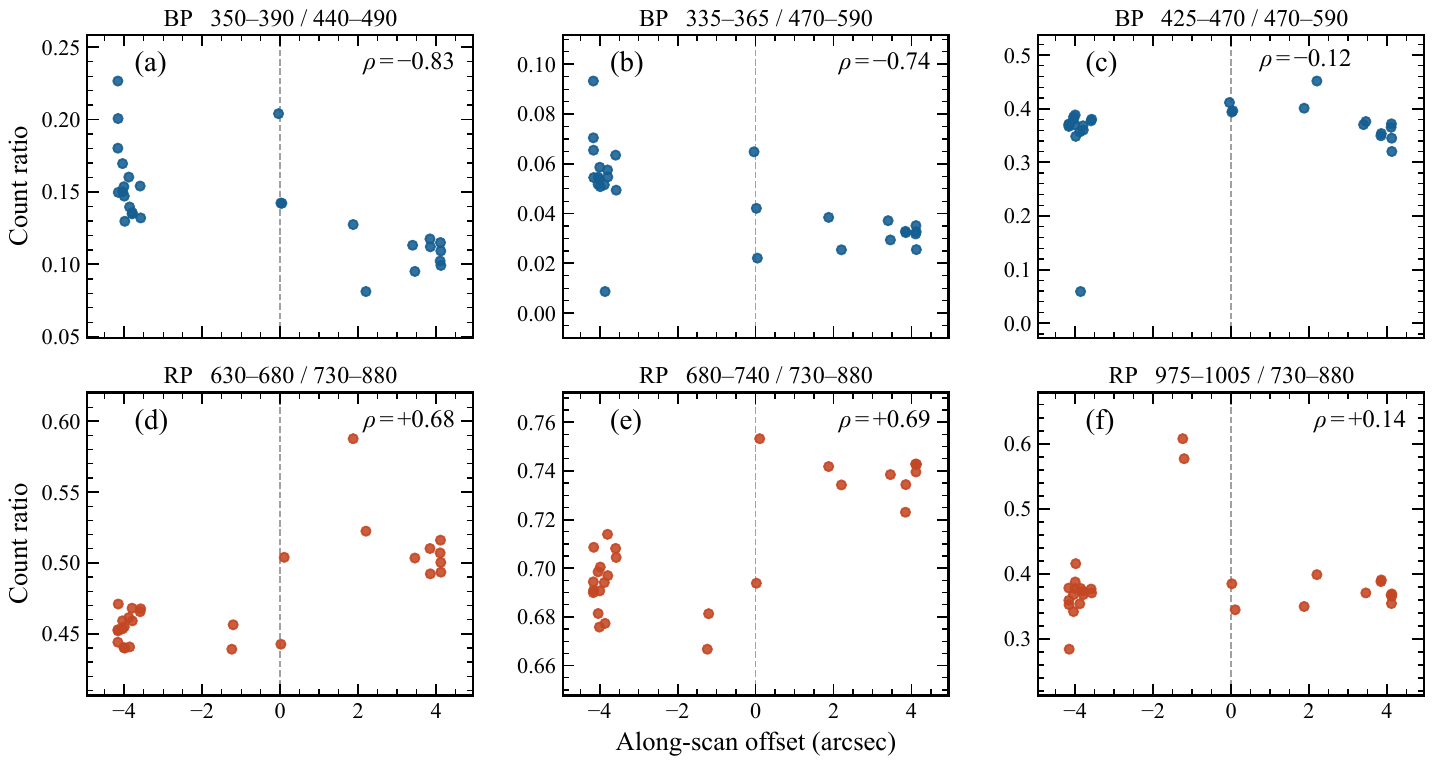}
  \caption{\textbf{Gaia XP count ratios for TC as a function of
along-scan offset.}
Panels (a)--(c): Blue Photometer (BP) spectra.
Panels (d)--(f): Red Photometer (RP) spectra.
The wavelength intervals above each panel specify
the numerator and denominator of each count ratio in nm.
The along-scan offset is the signed projection of the
separation vector from 074 to TC onto the Gaia scan direction.
Each point represents one transit. The Spearman rank
correlation coefficients ($\rho$) were calculated using
all 28 transits in each panel.}
  \label{fig:xp}
\end{figure}

\clearpage
\begin{figure}[!htbp]
  \centering
  \includegraphics[width=.93\linewidth]{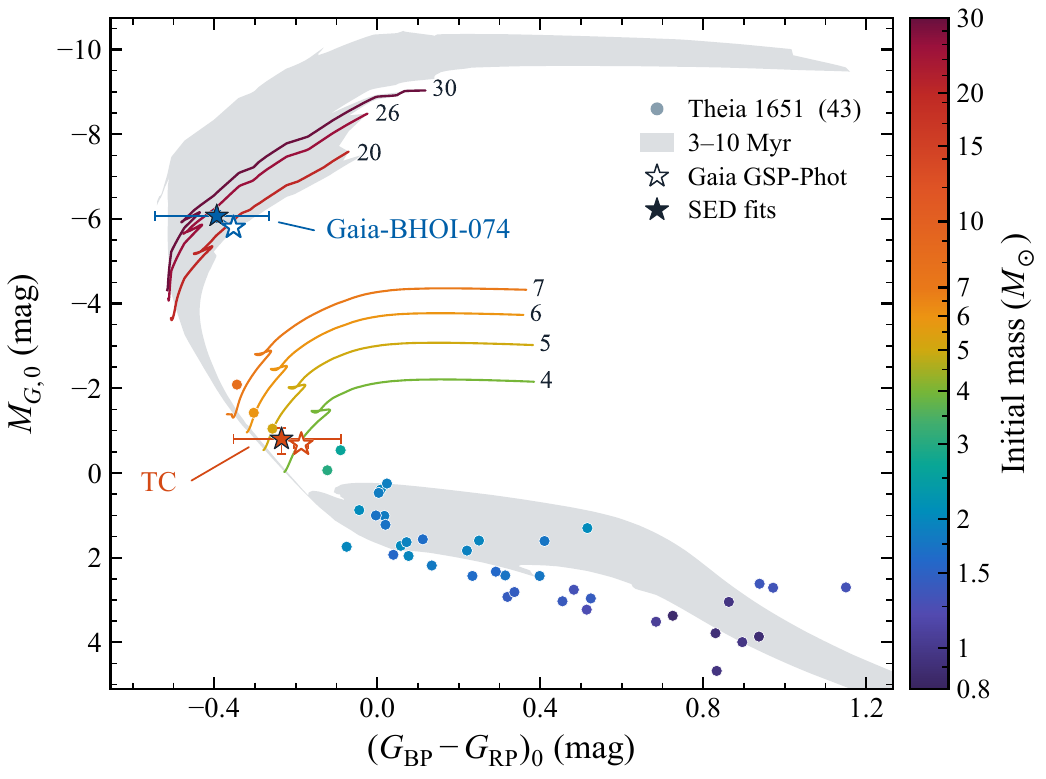}
  \caption{\textbf{Dereddened colour--magnitude diagram of 074, TC and the Theia~1651 comparison stars.}
  Circles show 43 comparison stars, coloured by their initial masses from Gaia GSP-Phot\cite{Creevey2026}.
  The MIST evolutionary tracks use the same colour scale. Numbers give initial masses in solar units.
  Grey shading spans the region covered by single-star isochrones from 3 to 10\,Myr.
  Blue and orange stars mark 074 and TC, respectively. Open and filled stars use extinction estimates from GSP-Phot and the SED fits, respectively.
  Error bars reflect only the uncertainty in the extinction correction.}
  \label{fig:cmd}
\end{figure}

\clearpage
\begin{table}[!htbp]
  \small
  \caption{\textbf{Projected separations and relative motions}}
  \label{table:compar}
  \renewcommand{\arraystretch}{1.64}
  \setlength{\tabcolsep}{2pt}
  \begin{tabular*}{\linewidth}{@{\extracolsep{\fill}}lccc@{}}
  \toprule
  \textbf{Quantity} &
  \textbf{V404 Cygni}\cite{Burdge2024} &
  \textbf{MWC 656}\cite{Gandhi2026} &
  \textbf{Gaia-BHOI-074} \\
  \midrule
  Outer star &
  Subgiant &
  \shortstack{A-type star} &
  \shortstack{B-type MS star} \\
  Angular separation (arcsec) &
  1.43 & 17.8 & 4.827 \\
  Projected separation (au) &
  $\sim$3500 & 35200 & 9655 \\
  Relative proper motion (mas yr$^{-1}$) &
  0.081 & 0.052 & 0.0266 \\
  Adopted total mass ($M_\odot$) &
  10.9 & 11.06 & 50.12 \\
  Relative transverse speed (km s$^{-1}$) &
  0.92 & 0.49 & 0.252 \\
  $|\Delta\gamma|_{\max}$ (km s$^{-1}$) &
  2.16 & 0.57 & 3.02 \\
  \botrule
  \end{tabular*}
\begin{tablenotes}
\item[]
$|\Delta\gamma|_{\max}$ denotes the maximum systemic
radial-velocity difference compatible with gravitational
binding at zero line-of-sight separation.
\end{tablenotes}
\end{table}

\end{document}